\documentclass{article}
\usepackage{spconf,amsmath,amssymb,graphicx,booktabs,multirow,cite,url,balance,float,enumitem,capt-of}

\setlist[itemize]{leftmargin=2.5em, itemsep=0pt, topsep=1pt, parsep=0pt, partopsep=0pt}
\title{DIFFUGUE: DISCRETE DIFFUSION LANGUAGE MODELING\\
FOR SYMBOLIC MUSIC REPRESENTATION AND GENERATION}

\name{Langchu Huang \qquad Yang Xu}
\address{Department of Computer Science and Engineering\\
Southern University of Science and Technology, Shenzhen, China\\
\texttt{langchuhuang@gmail.com \qquad xuyang@sustech.edu.cn}}

\begin{document}
\ninept
\maketitle

\begin{abstract}
Symbolic music is organized through rich interactions across time and voices, making score generation fundamentally dependent on surrounding musical context. This setting is well suited to discrete diffusion language models, whose bidirectional attention and flexible generation order allow arbitrary score regions to be reconstructed from preserved context. We introduce \emph{Diffugue}, a family of discrete diffusion language models for symbolic music, built on an interleaved ABC representation, a structure-aware BPE tokenizer, and bidirectional masked pre-training over 2.5B tokens. To exploit the parallelism of diffusion while preserving local musical dependencies, we further propose \emph{bar-hop decoding}, which coordinates parallel updates along voice--measure structure. Experiments show that Diffugue is particularly effective for voice infilling, where the generated material can exploit both surrounding temporal context and preserved voices, while bar-hop substantially reduces inference latency without sacrificing generation quality. Frozen-backbone probing further shows that the generative diffusion objective yields transferable musical representations. Together, these results suggest a natural alignment between discrete diffusion and the structured, editable nature of symbolic music.
\end{abstract}


\section{Introduction}

A musical score forms a structured canvas of events distributed across time and voices. The interpretation of a note depends on its temporal surroundings, the voices sounding alongside it, and its role in the local musical context. Conditional generation makes these dependencies especially visible. Reconstructing a missing voice requires consistency with the preserved voices and with musical material before and after the gap. Conventional autoregressive language models, whose factorization conditions each token on a preceding prefix, are not naturally aligned with this form of multidirectional context.

Discrete diffusion language models (dLLMs) provide bidirectional attention and a flexible generation order, allowing arbitrary subsets of a sequence to be revised or reconstructed from surrounding context~\cite{sahooSimpleEffectiveMasked2024,ouYourAbsorbingDiscrete2025,nieLargeLanguageDiffusion2025}. Yet these capabilities are not equally useful in every domain. General-purpose language generation remains largely sequential: conversations unfold turn by turn, agent actions depend on preceding states, and practical decoding schemes often recover some form of blockwise left-to-right progression. Much of diffusion's any-order flexibility is therefore difficult to exploit. Symbolic music offers a more natural setting. A complete score is an explicit editable canvas, with measures and voices providing regions that can be masked, revisited, and developed in parallel. Its structure thus maps naturally onto the bidirectional and any-order capabilities of discrete diffusion.

ABC notation~\cite{walshawABCStandard21} provides a compact textual realization of this score canvas and has recently been adopted in large symbolic music language models such as MuPT, ChatMusician, and NotaGen~\cite{quMuPTGenerativeSymbolic2024,yuanChatMusicianUnderstandingGenerating2024a,wangNotaGenAdvancingMusicality2025}. Prior symbolic diffusion models have explored piano-roll and other structured representations~\cite{plasserDiscreteDiffusionProbabilistic2023,minPolyffusionDiffusionModel2023}. ViTex further enables visual instrumental-texture control for eight-measure multi-track generation through discrete diffusion conditioned on texture and chord progressions~\cite{yiViTexVisualTexture2026}. These approaches emphasize structured score generation and controllability, while discrete diffusion as a general-purpose ABC language model remains underexplored. More importantly, directly applying token-level diffusion does not by itself exploit the structure of a score: representation and tokenization must preserve meaningful boundaries, while decoding should exploit the organization they reveal.

We introduce \emph{Diffugue}, a family of discrete diffusion language models designed around this structure. Our contributions are fourfold: \textbf{First}, we use an interleaved ABC serialization with a structure-aware BPE tokenizer that preserves structural boundaries while substantially compressing score text. \textbf{Second}, we pre-train bidirectional masked denoisers at three scales on 2.5B symbolic-music tokens and examine whether the generative objective also yields transferable musical representations through frozen-backbone probing. \textbf{Third}, we introduce \emph{bar-hop decoding}, a structure-aware policy that exploits the score canvas by advancing voice--measure regions in parallel while reducing local conflicts among simultaneously committed tokens. \textbf{Finally}, we evaluate Diffugue against similarly sized autoregressive models in terms of generation quality and inference efficiency across continuation and voice-infilling tasks. Our results show that Diffugue is particularly effective and efficient when generation can exploit the bidirectional context of a musical score.

\begin{figure*}[t]
  \centering
  \includegraphics[width=0.98\textwidth]{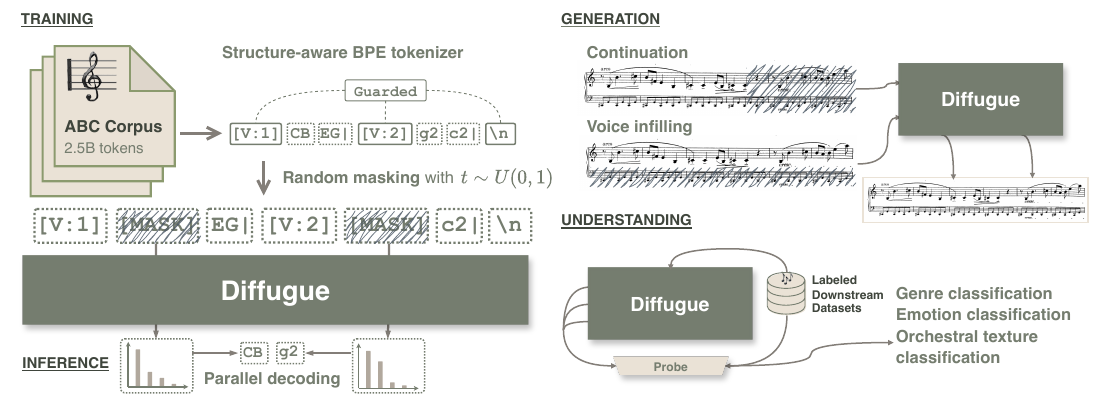}
  \caption{Overview of Diffugue. Interleaved ABC scores are compressed by a structure-aware BPE tokenizer and reconstructed through diffusion-time masking. The shared bidirectional backbone supports parallel conditional generation and frozen-backbone probing for music understanding.}
\end{figure*}

\section{Method}

\subsection{Score Representation and Tokenization}

ABC notation~\cite{walshawABCStandard21} provides a compact textual representation capable of encoding a wide range of score-level information. Its textual form makes it particularly suitable for language-model-based music generation~\cite{quMuPTGenerativeSymbolic2024,yuanChatMusicianUnderstandingGenerating2024a,wangNotaGenAdvancingMusicality2025} and cross-modal music systems~\cite{wuCLaMP2Multimodal2025}. A conventional multi-voice ABC file, however, does not necessarily place simultaneous musical content close together in a serialized sequence. We therefore adopt the interleaved ABC representation used by MuPT and NotaGen~\cite{quMuPTGenerativeSymbolic2024,wangNotaGenAdvancingMusicality2025}, which serializes the musical body as consecutive measure-level voice segments.

\begin{figure}[t]
  \centering
  \includegraphics[width=\columnwidth]{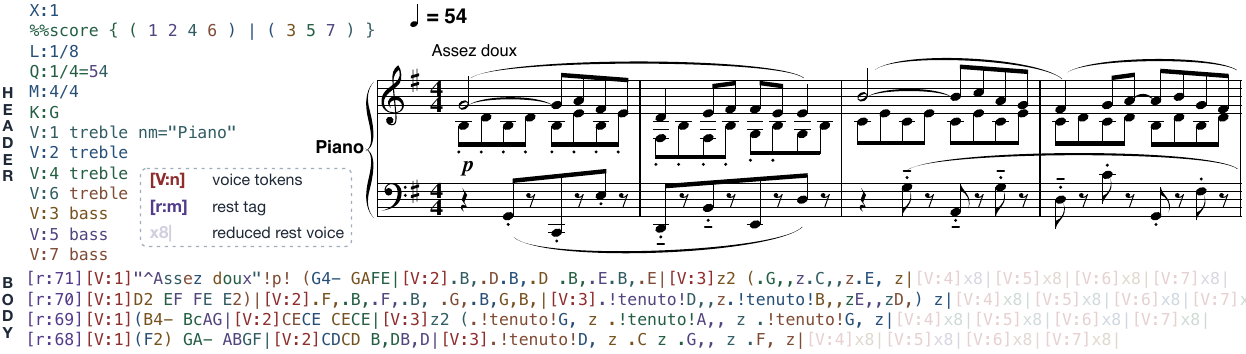}
  \caption{Interleaved ABC representation. Colored spans denote music-specific BPE tokens; guarded voice markers and newline boundaries preserve score structure.}
  \label{fig:abc_serialization}
\end{figure}

We train a BPE tokenizer~\cite{sennrichNeuralMachineTranslation2016} directly on the serialized ABC corpus. To preserve score structure, we guard (i) voice markers and (ii) newline boundaries during pre-tokenization. Frequent local notation patterns are therefore compressed into learned tokens without crossing these structural boundaries.

After ABC conversion, filtering, and deduplication, our corpus contains 2.5B tokens, with scores sourced primarily from MuseScore~\cite{musescorePlatform}. Starting from an ASCII base vocabulary, we learn a 10,000-token BPE vocabulary.

\subsection{Bidirectional Discrete Diffusion}

Diffugue uses a LLaMA-style Transformer~\cite{touvronLlamaOpenFoundation2023} equipped with bidirectional attention. To provide a stable anchor for attention during diffusion, we prepend a dedicated \texttt{<sink>} token that remains fixed during corruption and attends only to itself while remaining visible to all other positions~\cite{zhangOneTokenEnough2026}. Following masked diffusion language modeling~\cite{sahooSimpleEffectiveMasked2024,ouYourAbsorbingDiscrete2025}, for each clean sequence $x_0$, we sample $t\sim\mathcal{U}(0,1)$ and corrupt each token as
\begin{equation}
x_t^i =
\begin{cases}
m, & \text{with probability } t,\\
x_0^i, & \text{with probability } 1-t,
\end{cases}
\end{equation}
where $m$ denotes the mask token. The model is then trained to reconstruct the masked tokens with the following loss function:
\begin{equation}
\mathcal{L}(\theta; x_0, t)
=
-\frac{1}{Lt}
\sum_{i=1}^{L}
\mathbf{1}[x_t^i=m]
\log p_\theta(x_0^i\mid x_t),
\end{equation}
where $L$ denotes the length of $x$.

We pre-train Diffugue for 8 epochs on the full corpus with a batch size of 320, a peak learning rate $3\times10^{-4}$, and 4,096-token contexts, covering 93.1\% of samples in full. Model configurations are given in Table~\ref{tab:models}.

\begin{table}[t]
\centering
\footnotesize
\setlength{\tabcolsep}{2.5pt}
\begin{tabular*}{\columnwidth}{@{\extracolsep{\fill}}lrrrrrr@{}}
\toprule
Model & Params & Width & Layers & FFN & Heads & Head dim \\
\midrule
Diffugue-S & 0.12B & 768  & 12 & 3072 & 12 & 64 \\
Diffugue-M & 0.29B & 1024 & 16 & 4096 & 16 & 64 \\
Diffugue-L & 0.54B & 1280 & 20 & 5120 & 20 & 64 \\
\bottomrule
\end{tabular*}
\caption{Diffugue backbone configurations.}
\label{tab:models}
\end{table}

\begin{table*}[!t]
\begin{minipage}[t]{0.53\textwidth}
\vspace{0pt}
\centering
\setlength{\tabcolsep}{2.4pt}
\footnotesize
\renewcommand{\arraystretch}{1.18}
\begin{tabular*}{\linewidth}{@{\extracolsep{\fill}}lrrrrrrrr@{}}
\toprule
& \multicolumn{4}{c}{Voice infilling} & \multicolumn{4}{c}{Continuation} \\
\cmidrule(lr){2-5}\cmidrule(lr){6-9}
& \multicolumn{2}{c}{DCML} & \multicolumn{2}{c}{VGMIDI}
& \multicolumn{2}{c}{DCML} & \multicolumn{2}{c}{VGMIDI} \\
\cmidrule(lr){2-3}\cmidrule(lr){4-5}\cmidrule(lr){6-7}\cmidrule(lr){8-9}
Model & Target & Full & Target & Full & Target & Full & Target & Full \\
\midrule
NotaGen-X & \textbf{0.706} & \textbf{0.961} & 0.549 & 0.885
          & \textbf{0.856} & \textbf{0.966} & \textbf{0.853} & 0.945 \\
MuPT-550M & 0.563 & 0.945 & 0.506 & 0.912
          & 0.695 & 0.959 & 0.775 & \textbf{0.958} \\
\midrule
Diffugue-S & 0.622 & 0.956 & 0.584 & \textbf{0.932}
           & 0.659 & 0.942 & 0.734 & 0.931 \\
Diffugue-M & 0.636 & 0.954 & 0.593 & 0.927
           & 0.679 & 0.945 & 0.749 & 0.935 \\
Diffugue-L & 0.656 & 0.957 & \textbf{0.599} & 0.929
           & 0.689 & 0.944 & 0.747 & 0.935 \\
\bottomrule
\end{tabular*}
\caption{Conditional generation performance on voice infilling and continuation across DCML and VGMIDI. We report ACS on the generated target region (\emph{Target}) and the complete score (\emph{Full}).}
\label{tab:main_results}
\end{minipage}
\hfill
\begin{minipage}[t]{0.44\textwidth}
\vspace{0pt}
\centering
\setlength{\tabcolsep}{0.8pt}
\footnotesize
\begin{tabular*}{\linewidth}{@{\extracolsep{\fill}}lrrrrr@{}}
\toprule
{\scriptsize Method} & {\scriptsize Median (s) $\downarrow$} & {\scriptsize ms/char $\downarrow$} & {\scriptsize NFE $\downarrow$} & {\scriptsize Target ACS $\uparrow$} & {\scriptsize Full ACS $\uparrow$} \\
\midrule
\multicolumn{6}{l}{\textit{Voice infilling}} \\
Global-conf. & 3.002 & 3.931 & 190.4 & 0.613 & 0.942 \\
Bar-hop & \textbf{0.337} & \textbf{0.474} & \textbf{8.8} & \textbf{0.635} & \textbf{0.947} \\
NotaGen-X & 9.744 & 11.253 & -- & 0.628 & 0.933 \\
MuPT-550M & 23.176 & 27.045 & -- & 0.541 & 0.932 \\
\midrule
\multicolumn{6}{l}{\textit{Continuation}} \\
Global-conf. & 6.615 & 6.094 & 373.7 & 0.706 & 0.940 \\
Bar-hop & \textbf{4.773} & \textbf{4.259} & \textbf{272.8} & 0.708 & 0.940 \\
NotaGen-X & 11.079 & 9.363 & -- & \textbf{0.855} & 0.958 \\
MuPT-550M & 9.832 & 8.465 & -- & 0.725 & \textbf{0.959} \\
\bottomrule
\end{tabular*}
\caption{Batch-size-1 inference efficiency pooled across DCML and VGMIDI for voice infilling and continuation. Global-conf. and bar-hop use Diffugue-L; NFE is reported for Diffugue only.}
\label{tab:runtime}
\end{minipage}
\end{table*}

\subsection{Decoding Strategy}

Discrete diffusion language models naturally support parallel decoding, but aggressive parallel unmasking can degrade quality when simultaneously committed tokens are strongly dependent~\cite{zhangGenerationOrderParallel2026}. We exploit the structural boundaries retained by our tokenizer to organize decoding around \emph{voice--measure regions}. A voice--measure region is the musical token span for one voice within one measure, bounded on the left by a voice marker and on the right by the next voice marker or newline boundary (Fig.~\ref{fig:abc_serialization}).

We consider three decoding strategies:
\begin{itemize}
    \item \textbf{Global-confidence}: commits only the globally most confident masked token at each denoising step.
    \item \textbf{Left-to-right}: commits masked tokens sequentially according to their serialized order.
    \item \textbf{Bar-hop}: commits the most confident masked token in every active voice--measure region at each denoising step, where a region remains active while it contains masked tokens. This allows multiple voice--measure regions to advance in parallel.
\end{itemize}
All three strategies are compatible with standard sampling controls such as temperature and top-$p$; for controlled comparison, all experiments use greedy decoding. Bar-hop therefore increases parallelism across the score while limiting each voice--measure region to a single new commitment per denoising step.

\section{Experiments}

We evaluate Diffugue from three perspectives: \textbf{conditional generation quality}, \textbf{inference efficiency}, and \textbf{representation quality}. We first compare Diffugue with autoregressive symbolic music models on continuation and voice-infilling tasks, then analyze the efficiency of bar-hop decoding, and finally probe the learned representations on classification tasks.

\subsection{Conditional Generation}

We evaluate Diffugue on two forms of conditional score generation:
\begin{itemize}
    \item \textbf{Continuation}: given the score header and the first two thirds of the piece, the model generates the remainder.
    \item \textbf{Voice infilling}: one voice is removed throughout the score, while the header and all other voices are retained as context.
\end{itemize}

Experiments are conducted on two stylistically distinct corpora: \textbf{DCML}~\cite{dcmlabDCMLCorpora2024}, which primarily contains Western classical and tonal art music, and \textbf{VGMIDI}~\cite{ferreiraLearningGenerateMusic2019}, which consists of video-game music with a different compositional style and texture.

Generative systems of similar scale but different architectures are considered for comparison:
\begin{itemize}
    \item \textbf{Diffugue-L} (0.54B), our bidirectional diffusion model;
    \item \textbf{NotaGen-X} (0.52B), based on a hierarchical decoder~\cite{wangNotaGenAdvancingMusicality2025};
    \item \textbf{MuPT-550M} (0.55B), a decoder-only Transformer~\cite{quMuPTGenerativeSymbolic2024}.
\end{itemize}

For voice infilling, the autoregressive baselines recover the missing voice measure by measure, feeding each completed measure back into the context, whereas Diffugue reconstructs all masked target spans directly from the full score canvas. For both tasks, the target canvas length is sampled from the empirical length distribution conditioned on the visible context. Unless otherwise specified, Diffugue uses bar-hop decoding in all generation experiments. Generation quality is measured using CLaMP~2 similarity (ACS)~\cite{wuCLaMP2Multimodal2025}, computed as the cosine similarity between CLaMP~2 embeddings of the generated score and the corresponding reference. We report both target-region ACS and full-score ACS.

Voice infilling reveals the clearest advantage for Diffugue. On DCML, Diffugue-L approaches NotaGen-X, while on VGMIDI it achieves the highest target ACS; all three Diffugue scales also outperform both autoregressive baselines on this metric. Prefix continuation presents a different pattern: NotaGen-X obtains the highest target ACS on both corpora, while MuPT-550M achieves the best full-score ACS on VGMIDI. Overall, these results support our central hypothesis that bidirectional diffusion is particularly advantageous when generation can exploit preserved multidirectional score context.

\subsection{Inference Efficiency}

\begin{figure}[!t]
\centering
\includegraphics[width=\linewidth]{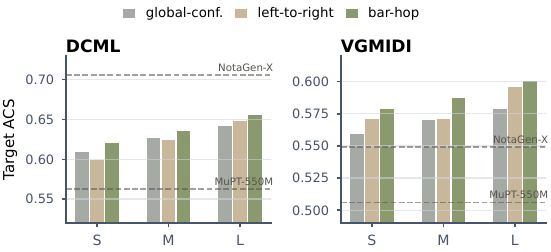}
\caption{Voice-infilling Target ACS across Diffugue scales under global-confidence, left-to-right, and bar-hop decoding. Dashed lines indicate autoregressive baselines.}
\label{fig:strategy}
\end{figure}

To evaluate decoding efficiency, we benchmark Diffugue-L with global-confidence decoding, bar-hop, and the similarly sized NotaGen-X and MuPT-550M baselines. Global-confidence decoding commits only the globally most confident masked token after each denoiser forward pass, whereas bar-hop commits one token in every active voice--measure region. Experiments cover all examples from DCML and VGMIDI, using a batch size of 1 on NVIDIA RTX 6000 Ada GPUs. Each model is loaded once, with ten warm-up examples excluded from timing.

We report median latency, milliseconds per character, NFE, and Target/Full ACS. Milliseconds per character normalizes latency by the length of the canonical ABC reference target, providing a tokenizer-independent measure that does not reward truncated outputs. NFE denotes the mean number of full denoiser forward evaluations and is reported only for Diffugue. The ACS scores provide a corresponding check on generation quality.

Voice infilling exposes many simultaneous voice--measure regions, giving bar-hop substantial room for parallel decoding. Mean NFE falls from 190.4 to 8.8, and median latency drops from 3.002 to 0.337 seconds. Bar-hop is consequently much faster than both global-confidence decoding and the autoregressive baselines. The speedup comes with no loss in reconstruction quality; Target ACS and Full ACS improve slightly under bar-hop.

Continuation presents a different regime. Its masked suffix exposes fewer simultaneously active voice--measure regions, leaving less parallelism for bar-hop to exploit. Even so, bar-hop reduces mean NFE by 27.0\% and lowers median latency from 6.615 to 4.773 seconds, with generation quality remaining essentially unchanged.

Figure~\ref{fig:strategy} further illustrates the role of decoding order. Naively increasing the number of tokens committed in parallel can degrade generation quality because simultaneous commitments may conflict with local musical dependencies. Bar-hop reduces such conflicts by aligning parallel updates with voice--measure structure, enabling greater parallelism without sacrificing local consistency. In several settings, it even improves Target ACS over more conservative decoding orders, showing that generation order affects quality as well as efficiency.

\subsection{Representation Probing}

The masked-reconstruction objective of discrete diffusion language models resembles the learning paradigm of BERT-style representation models~\cite{devlinBERTPretrainingDeep2019}. This raises a natural question: does Diffugue also learn useful musical representations? To investigate this, we freeze the pretrained backbone and train only a lightweight scalar mixture of hidden layers and a linear classification head on three downstream tasks:
\begin{itemize}
    \item \textbf{WikiMT}~\cite{wuCLaMP2Multimodal2025}: piece-level genre classification;
    \item \textbf{VGMIDI}~\cite{ferreiraLearningGenerateMusic2019}: piece-level emotion classification;
    \item \textbf{OTC}~\cite{leCorpusDescribingOrchestral2022}: localized orchestral-texture classification.
\end{itemize}
WikiMT and VGMIDI probe global musical attributes, whereas OTC examines localized structure within individual measures and instrument tracks. Because voice markers and newline boundaries are explicitly guarded during tokenization, the target instrument span within each annotated measure can be recovered exactly from the token sequence. We therefore pool only the corresponding hidden states to obtain a localized measure-level representation. All inputs are serialized as ABC notation; WikiMT and VGMIDI use five-fold evaluation, whereas OTC follows its official split.

In addition to Diffugue-S/M/L, we include \textbf{Diffugue-S-BERT}, a matched-scale ablation trained with a fixed 20\% masking rate instead of diffusion-time corruption. Published symbolic encoders, including MusicBERT~\cite{zengMusicBERTSymbolicMusic2021}, CLaMP~2~\cite{wuCLaMP2Multimodal2025}, MidiBERT~\cite{chouMidiBERTPiano2024}, and M2BERT~\cite{wangImprovingBERTSymbolic2025}, provide external references where results are available.

\begin{figure}[t]
\centering
\includegraphics[width=\columnwidth]{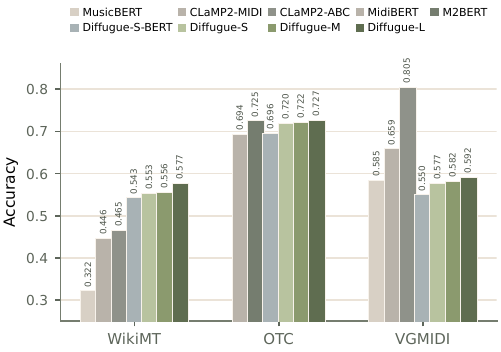}
\caption{Frozen-backbone representation probing accuracy. Diffugue-S-BERT uses fixed-rate masking at the Diffugue-S scale. Only reported baseline results are shown.}
\label{fig:probes}
\end{figure}

Figure~\ref{fig:probes} shows that the generative diffusion objective also yields useful musical representations. At the matched 0.12B scale, Diffugue-S consistently outperforms Diffugue-S-BERT across all three tasks, indicating that diffusion-time corruption yields more transferable representations than fixed-rate masking in this matched-scale comparison. Despite being trained primarily for generation, Diffugue is competitive with specialized symbolic encoders: it achieves the best WikiMT and OTC accuracy, although CLaMP~2-ABC remains substantially stronger on VGMIDI. Representation quality also improves consistently with model scale across all three tasks. This pattern suggests that the pre-training objective plays a substantial role in the transferability of the learned representations. These results show that bidirectional diffusion learns transferable musical structure beyond its immediate role in generation.

\section{Discussion and Limitations}

Beyond the evaluated continuation and voice-infilling settings, treating the complete score as an editable canvas enables substantially more flexible conditioning. Arbitrary regions can be masked to support rewriting, insertion, or extension, including the addition of new voices. Because ABC retains symbolic musical annotations, the visible score can also serve as a structured prompt: chord symbols, dynamics, articulations, and expressive markings can be placed alongside masked regions to specify local musical intent. For example, annotations such as \texttt{"Em7"}, \texttt{"ff"}, or \texttt{"dolce"} can provide harmonic, dynamic, or expressive cues to the bidirectional model. Such conditioning requires no architectural modification. Its controllability and perceptual effectiveness, however, remain to be systematically evaluated.

Our evaluation also has several limitations. ACS measures embedding similarity rather than perceptual quality and does not directly capture musical preference or coherence. More fundamentally, generation operates on a pre-specified masked canvas: when the allocated region is mismatched with the musical content to be generated, the model cannot dynamically expand or contract the canvas. Future work should therefore combine perceptual evaluation with more flexible length modeling and stronger structural constraints.

\section{Conclusion}

We presented \emph{Diffugue}, a discrete diffusion language model that treats a symbolic score as an editable structured context. By combining interleaved ABC serialization, structure-aware tokenization, bidirectional masked pre-training, and bar-hop decoding, Diffugue supports efficient reconstruction of arbitrary score regions while respecting voice--measure structure. Experiments show that Diffugue is particularly effective for voice infilling, where generation can exploit preserved multidirectional score context. Bar-hop further accelerates inference substantially without degrading generation quality, and the pretrained diffusion backbone yields transferable musical representations. Together, these results suggest that discrete diffusion is naturally suited to structured symbolic music.

\clearpage
\balance
\bibliographystyle{IEEEbib}
\bibliography{refs}

\end{document}